\documentclass[a4paper,fleqn]{cas-dc}

\usepackage[numbers]{natbib}
\usepackage{datetime2}

\begin{document}
\let\WriteBookmarks\relax
\def\floatpagepagefraction{1}
\def\textpagefraction{.001}
\shorttitle{A plasma source ...}
\shortauthors{P.~Muggli et~al.}

\title [mode = title]{A vapor source for on-axis external injection of an electron bunch in the AWAKE accelerator}                      


\author[1,2]{Patric~Muggli}
\affiliation[1]{Max Planck Institute for Physics, 85748 Garching bei Muenchen, Germany}
\affiliation[2]{CERN, 1211 Geneva 23, Switzerland}
\author[3]{Daniel~Easton}
\author[3]{Justin~Pisani}
\author[3]{Jim~Uncles}
\affiliation[3]{GWA, Cambridge, CB4 0WS UK}
\author[2]{Michele~Bergamaschi}
\author[2]{Marlene~Turner}

\begin{abstract}
Plasma wakefield accelerators have demonstrated the ability to accelerate charged particles with high accelerating gradients. %
The Advanced Wakefield Experiment (AWAKE) exploits this concept and uses high-energy proton bunches to drive plasma wakefields. %
AWAKE has successfully demonstrated that a proton bunch can be self-modulated into a train of microbunches that resonantly excite large-amplitude wakefields in a single laser-ionized rubidium plasma. %
The next experimental objective is to explore the acceleration of a 150\,MeV electron bunch injected on-axis into a separate accelerator plasma (ACP) after the self-modulation plasma (SMP). %
In this paper, we describe how a dual plasma configuration can be used to realize this objective using a combination of the existing AWAKE plasma source structures and a custom central three port injection-piece region. %
We outline a design that supports on-axis electron injection, identify the challenges involved, and how these can be resolved. %
We also show that essential diagnostics can be integrated into the updated experimental layout to allow successful operation of the experiment. %
The experimental design outlined here will enable on-axis injection of the electron bunch that can be accelerated to GeV-scale energies over 10\,m whilst maintaining beam quality. %
We show that the design satisfies the main requirements for the next experiments. %
These represent an essential second step towards developing a longer accelerator structure capable of producing electron beams with energies greater than 100\,GeV. 
\end{abstract}




\maketitle

\section{Introduction}

Plasma wakefield accelerators have demonstrated their ability to accelerate charged particles with a very high accelerating gradient~\cite{blumenfeld,positrons,picksley}. %
The source of energy driving the wakefields is an intense laser pulse~\cite{tajima} or a relativistic charged particle bunch~\cite{chen}. %
There are three options for accelerating bunches to very high energies ($>100\textrm{\,GeV}$). %

The first one, and most typical one, is staging~\cite{rosenzweigstaging}, which involves using multiple consecutive acceleration plasmas, each requiring a fresh driver~\cite{rosenzweig}. %
However, such staged acceleration remains a major challenge. %
In the case of a particle bunch driver (the plasma wakefield accelerator or PWFA), the energy gain per accelerated particle can be on the order of twice the energy per particle of the drive bunch~\cite{transformerratio1}. %
An energy gain of 42\,GeV in 85\,cm by 42\,GeV electrons was measured~\cite{blumenfeld}, i.e., an effective transformer ratio of one~\cite{transformerratioexp}. %

The second one is to shape the drive bunch in time so that the transformer ratio~\cite{transformerratio1} can reach values of five~\cite{transformerratioexp2} or more~\cite{transformerratioexp}. %
With a driver with energy of 10-20\,GeV (as contemplated e.g. for collider applications) energy gains exceeding 100\,GeV could be reached in a single plasma. %
However, energy conservation requires lowering the charge of the witness bunch or increasing that of the drive bunch as the energy gain increases. %
Achieving a large transformer ratio ($>2$) at witness bunch charges relevant to collider applications remains a challenge. %

The third option is to use a driver with very high energy per pulse (laser wakefield accelerator or LWFA) or with very high energy per particle and per bunch (PWFA). %
This is the option chosen and explored by AWAKE (Advanced Wakefield Experiment): driving wakefields in a single plasma with a high-energy proton bunch with 400\,GeV per particle (CERN SPS)~\cite{lotov200}, or in the future even 7\,TeV (CERN LHC)~\cite{7TeV} per particle. %
However, these bunches are long, typically $>$150\,ps, and not suitable for driving large amplitude accelerating wakefields according to the single bunch scaling\footnote{Assuming $\omega_{pe}\sigma_t=\sqrt{2}$ and $\omega_{pe}\sigma_r/c=1$, where $\sigma_r$ is the rms transverse bunch size.}~\cite{dawson}: $E_{acc}\cong E_{WB}=m_ec\omega_{pe}/e =\frac{\sqrt{2}m_ec}{e}\frac{1}{\sigma_t}$, where $E_{acc}$ is the accelerating electric field, $E_{WB}$ is the cold plasma wavebreaking field, $\sigma_t$ is the rms bunch duration, $m_e$ is the electron mass, $c$ is the speed of light in vacuum, $e$ is the 
elementary charge, and $\omega_{pe}=(n_{e0}e^2/\varepsilon_0m_e)^{1/2}$ is the electron plasma frequency, with $n_{e0}$ the  plasma electron density and $\varepsilon_0$ the vacuum permittivity. %
The corresponding plasma electron density is $n_{e0}=\frac{2\varepsilon_0m_e}{e^2}\frac{1}{\sigma_t^2}$. %

When propagating in an underdense plasma and when focused to less than a plasma skin depth ($c/\omega_{pe}$), such bunches are subject to the self-modulation (SM) instability~\cite{kumar}. %
SM transforms the long, continuous bunch into a train of microbunches with the period of the wakefields. %
The train of microbunches can then resonantly drive wakefields to large amplitudes. 

AWAKE demonstrated that: SM of a 400\,GeV, 170-200\,ps-long proton bunch occurs~\cite{karl,marlene}; SM can be seeded and made reproducible in time with a relativistic ionization front (RIF)~\cite{fabian} or with a short electron bunch~\cite{livio,nikita}; the amplitude of SM is also made reproducible when seeding with the RIF~\cite{arthur}; SM saturates over plasma lengths shorter than 5\,m~\cite{arthurreprod,jan}; and the development of SM can be influenced by imposing linear plasma density gradients along the bunch trajectory~\cite{falk,pablo}. %

Acceleration of test electrons to GeV energies was also demonstrated~\cite{nature,royal}. %
Imposing a positive (linear) density gradient~\cite{nature,royal}, or a step in density, made the energy gain larger than with a constant density~\cite{nature,royal,fern}. %
The step also made the accelerating gradient constant over the last meters of the plasma. %
In these cases, test electrons were externally injected off-axis into the self-modulation plasma (SMP). %

Most previous experiments were performed with a laser-ionized plasma in a rubidium (Rb) vapor source, approximately 10\,m long~\cite{vaporsource,plyushchev2017rubidium,fabian}. %
The source, based on a thermal system for the vapor, and on laser field-ionization for the plasma creation (RbI$\rightarrow$RbII) provides a plasma with density uniform to $\delta n_{e}/n_{e0}<0.25\%$, where $\delta n_e$ is the local plasma electron density deviation from $n_{e0}$.  %
This density uniformity is required for injection and acceleration of the electron bunch in the $\approx100^{th}$ period of the wakefields from the seed. %

\begin{figure*}
    	\centering
    	\includegraphics[width=0.9\linewidth]{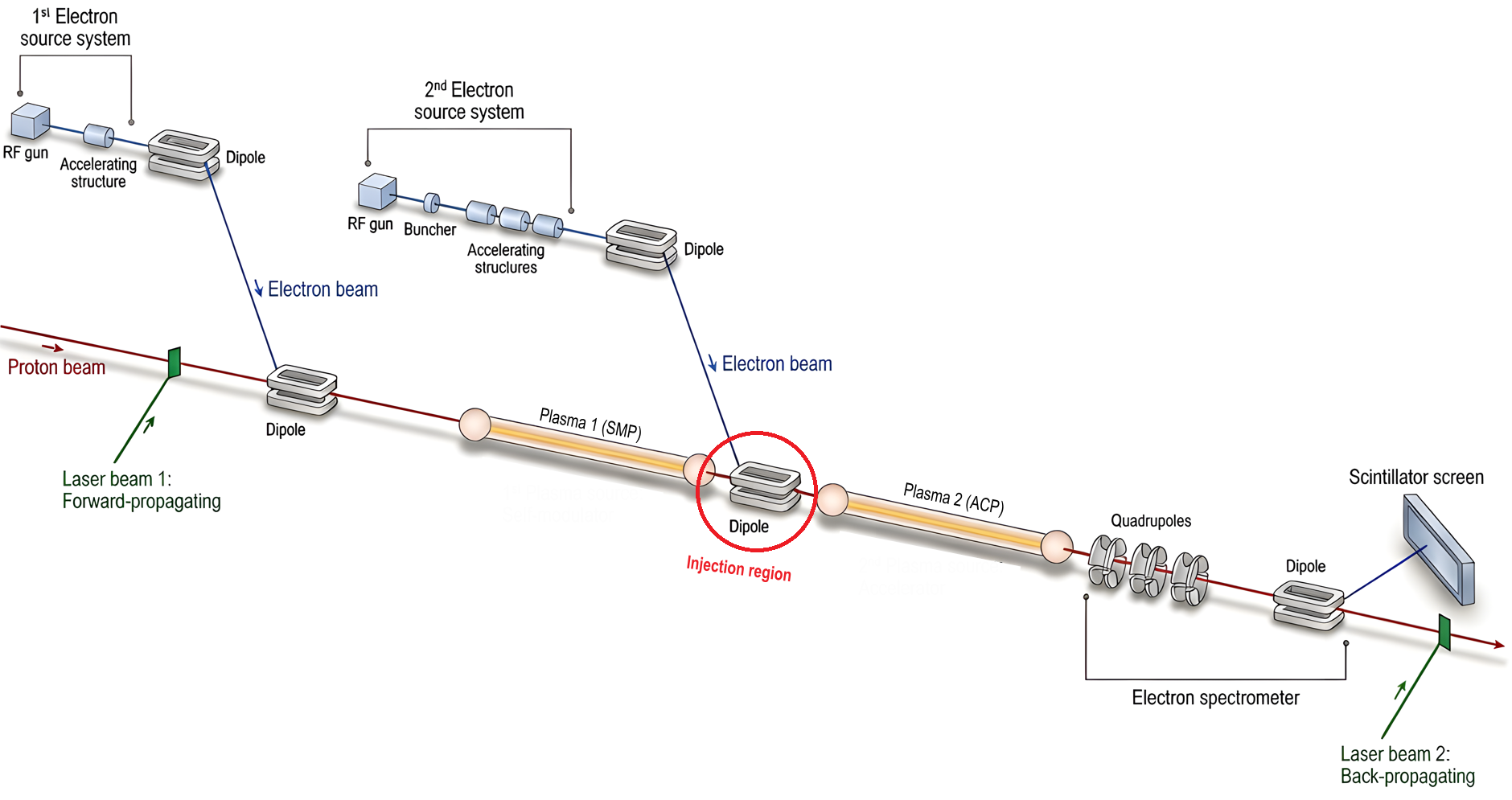}
    	\caption{Schematic of the experimental setup. %
        The first electron source (20\,MeV) is for seeding of SM in the SMP, the second one (150\,MeV) for injection into the ACP. %
        The red circle shows the location of the injection-piece described in the text and Fig.~\ref{MechDesign}. %
        Selected diagnostics shown. %
        Credit: Collette Pakuza, CERN.}
    	\label{Experiment}
    \end{figure*}

Next experiments~\cite{muggli,AWAKESymmetry} will aim at accelerating an electron bunch (as opposed to test electrons), injected on axis, in a separate accelerator plasma (ACP) (Fig.~\ref{Experiment}), and at minimizing the relative energy spread and normalized emittance of the accelerated bunch by using matching and beam loading~\cite{veronica}. %
The ACP length will initially be approximately ten meters. %
It will then be replaced by a different type of plasma source, scalable in length, a discharge plasma source~\cite{DPS} or a helicon plasma source~\cite{HPS}, to demonstrate scaling of energy gain with plasma length. %
Unseeded SM in a discharge plasma source was already demonstrated~\cite{Carolina}. %
The effect of motion of light ions (helium) on SM was observed~\cite{marleneionmotion}.

In this \emph{Paper} we describe the design of the vapor source system producing two plasmas, and we show that it meets the requirements for the next injection/acceleration experiments. %

\section{Vapor source requirements}

The plasma source must satisfy a number of requirements.  

\begin{itemize}

    \item It must provide a density range from $1\times10^{14}$ to $1\times10^{15}\textrm{\,cm}^{-3}$ ($7\times10^{14}\textrm{\,cm}^{-3}$ predicted as optimum density for acceleration, $c/\omega_{pe}=\sigma_{r0}=200$\,\textmu\textrm{m}, the proton bunch transverse size at the SMP entrance). %
    It must provide the density uniformity required for acceleration in the ACP: $\delta n_{e}/n_{e0}<0.25\%$. %

    \item The source must allow for a density step in the SMP~\cite{lotovstep,fern}. %

    \item On-axis injection requires a gap in the plasma density between the SMP and the ACP. %
     The gap length must be kept as short as possible to minimize the decrease in wakefield amplitude resulting from the evolution/expansion of the self-modulated proton bunch transverse distribution in the gap where no wakefields are present~\cite{AWAKESymmetry}. %

    \item Although in principle the plasma densities of the SMP and ACP should be the same, for possible optimization of the energy gain, the two vapor and thus plasma densities must be independently adjustable over a range of a few percent. %

    \item The density transition at the ACP entrance must be sufficiently sharp as numerical simulation results show that the electron bunch injected within the proton bunch (where the accelerating field is maximum) would lead to a quality degradation of the witness bunch in the ramp~\cite{pablothesis}. %

    \item The extent of the ACP exit density ramp must be as short as possible to minimize emittance growth of the accelerated bunch. %

    \item The source must accommodate the necessary diagnostics. %
\end{itemize}

\section{Global design choices}
\begin{figure}
	\centering
	\includegraphics[width=1.0\columnwidth]{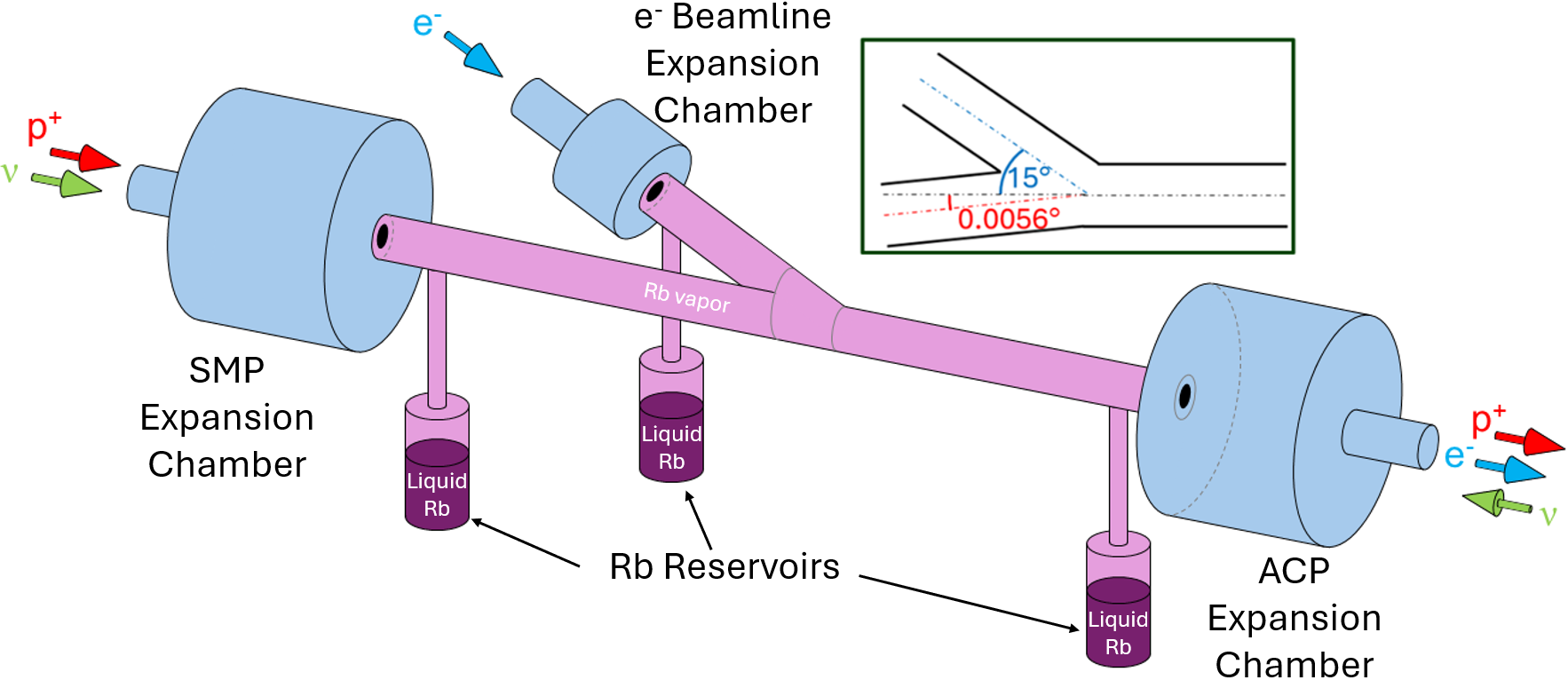}
	\caption{The vapor source concept (not to scale, not including beam diagnostics). %
    Hot zones containing Rb liquid in the reservoirs (dark) and vapor (light) in shades of pink. %
    Cold zones (expansion chambers) in blue. %
    In- and out going beams shown with arrows: proton bunch in red (p$^+$), electron bunch (e$^-$) in blue, and laser pulses ($\nu$) in green. 
    Expansion through the end apertures (black) also shown schematically. %
    Diagnostics not included. %
    Inset: angles between the three arms of the injection-piece. %
    }
	\label{VaporSourceGlobal}
\end{figure}
To minimize the gap length, the choice was made to use one continuous vapor column for the SMP, gap, and ACP (Fig.~\ref{VaporSourceGlobal}), and to use the ionization process to create the gap in plasma density in the continuous vapor density. %
The source reuses those that were used in previous experiments. %
They are connected through an injection-piece. %

To accommodate the incoming electron beam, the source has a third central expansion chamber (in addition to the ones at the entrance and exit of the proton bunch, all shown in blue on Fig.~\ref{VaporSourceGlobal}), and thus also a third reservoir to evaporate Rb. %
    
    \subsection{Injection-piece}
\begin{figure}
    	\centering
    	\includegraphics[width=1.0\columnwidth]{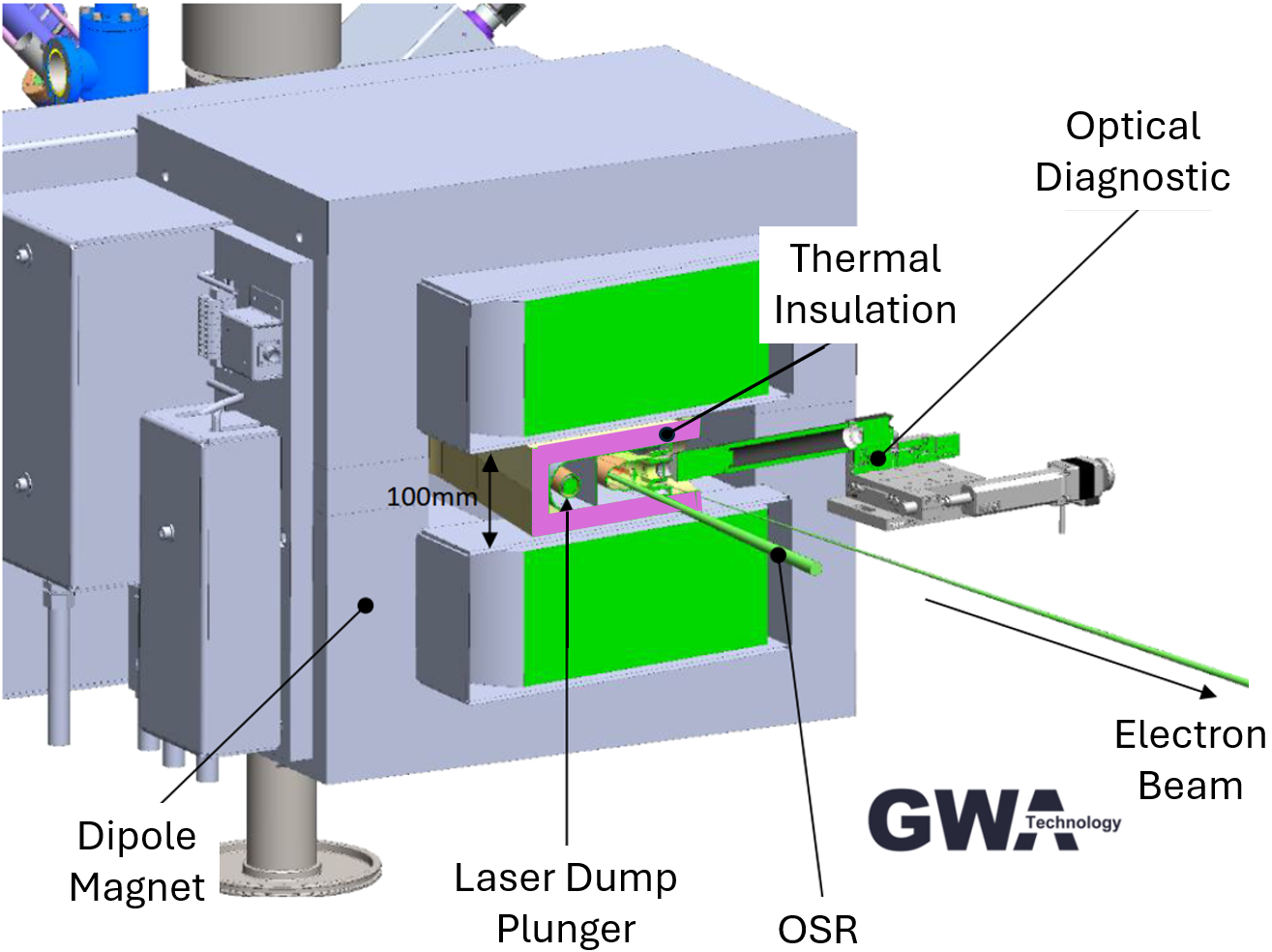}
    	\caption{Vertical cut of the injection-piece (insulation in pink color) inserted in the dipole magnet. %
        Large green rectangles: pole pieces of the magnet. %
        Access for the laser beam dump and OSR signal toward the bent electron beam, and x-y stage of the electron beam waist optical diagnostic shown. %
        }
    	\label{InMagnet}
    \end{figure}

    The source must accommodate the injection of the incoming electron bunch between the SMP and the ACP. %
    The integration is achieved by a custom three-port injection-piece (Figs~\ref{Experiment}, \ref{VaporSourceGlobal}) that merges the incoming electron bunch with the main beamline. %
    Importantly, the section of the source with the gap must fit within the limited vertical space of the dipole magnet (Fig.~\ref{InMagnet}) that bends the trajectory of the incoming electron bunch onto that of the proton bunch (inside the red circle on Fig.~\ref{Experiment}). %
    As well as providing the geometric adaptation between each port, the injection-piece also provides the central fixed mechanical reference point of the vapor source from which thermal expansion, contraction and alignment of the source is referenced. %
    The injection-piece must operate at high temperature. %
    This is achieved using a similar fluid circulation technique as successfully used in earlier experiments. %
    Despite the tight space constraints, it must also accommodate beam diagnostics necessary for the injection process. %
    These diagnostics must also operate at high temperature (up to $230^\circ\textrm{C}$) and in the Rb vapor environment. %
        
\begin{figure}
    	\centering
    	\includegraphics[width=1.0\columnwidth]{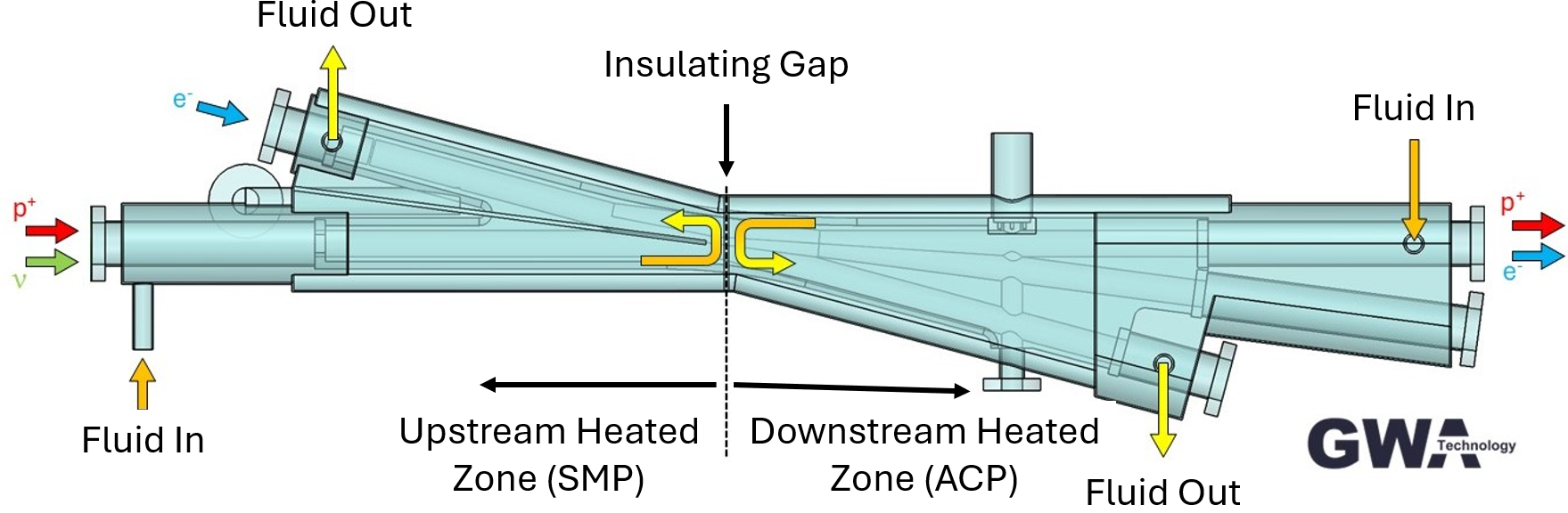}
        \includegraphics[width=1.0\columnwidth]{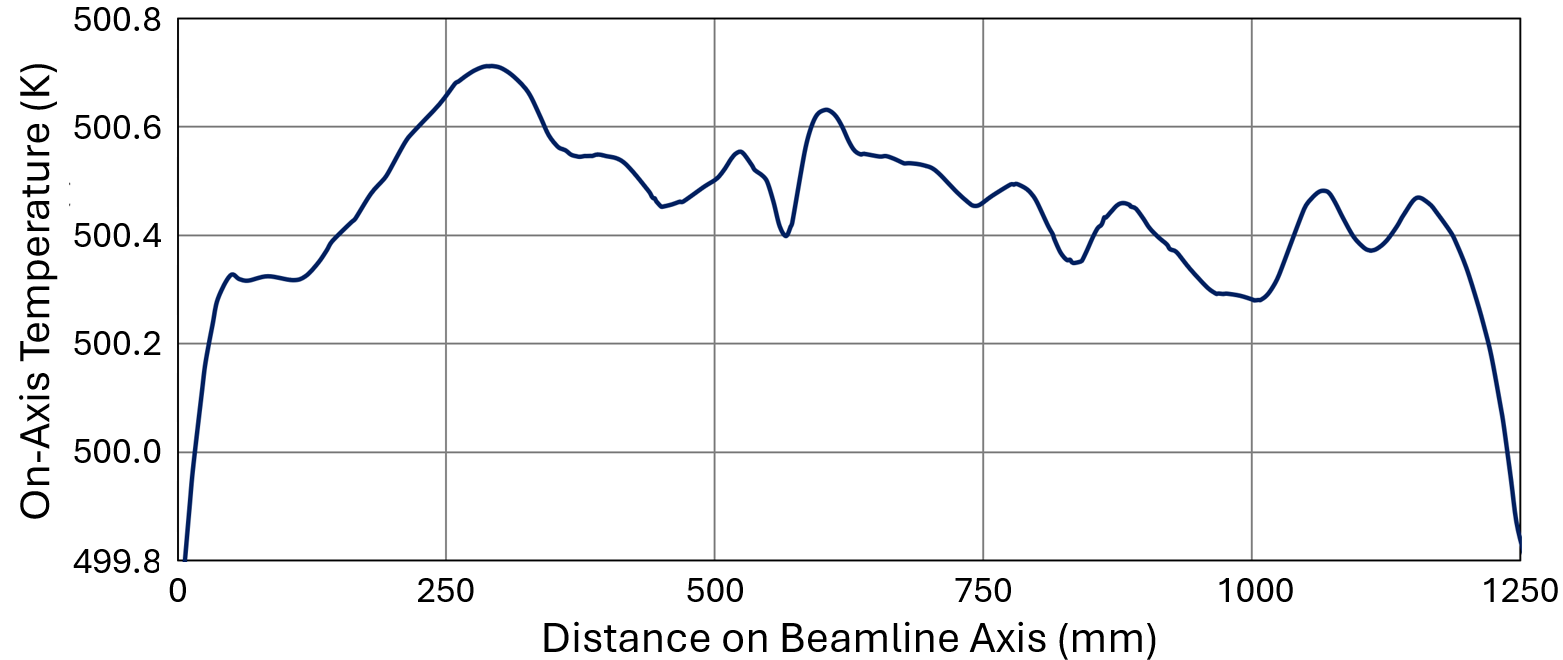}
        \includegraphics[width=1.0\columnwidth]{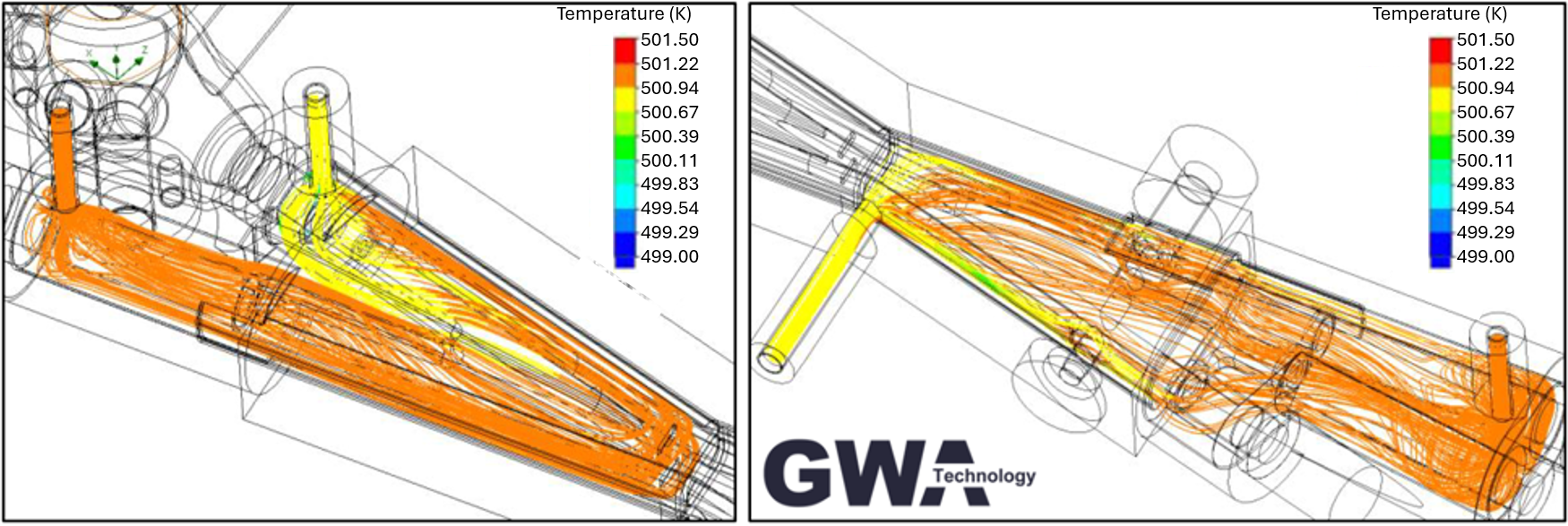}
    	\caption{Top: CAD (Computer-Aided Design) of the injection-piece showing the heating flow paths. %
        Middle: Simulation result showing typical temperature profile through the injection-piece on the proton beam axis.  Note the end dips are simulation related and would not exist in the fully thermally managed system. %
        Typical uniformity is better than $\pm0.5^\circ\mathrm{C}$ and can be optimized with further fluid studies. %
        Bottom: Flow lines and temperature in the two halves of the injection-piece, SMP (left) and ACP (right). %
        Temperatures of the fluid remain within $\pm0.5\,\mathrm{K}/500\,\mathrm{K}=\pm0.1\%$. %
        Inputs through the (thus warmer, orange color) orange inlets, output through the (thus colder, yellow color) yellow outlets. %
        This simulation shows temperatures for SMP and ACP both set to a nominal 500\,K but a set temperature difference between zones is possible. %
        }
    	\label{TwoFlows}
    \end{figure}

    While in principle the plasma densities of the SMP and ACP should be the same, the system is designed such that the two vapor and thus plasma densities can be independently adjusted to possibly optimize energy gain and bunch quality. %
    Different vapor densities are obtained by varying the wall temperatures of the respective sources. 
    The transition between the two temperatures/densities occurs in the gap region where density uniformity is not necessary since there is no plasma (only vapor) during the passage of the self-modulated proton bunch and electron bunch. %
    The first 4\,m of the SMP source are heated with electrical heaters to be able to impose a temperature/density step~\cite{MuggliVaporSource}. %
    The rest of the SMP source and the ACP source are heated by circulating a heat-transport liquid. %
    Figure~\ref{TwoFlows} (top) shows a schematic of the fluid flow through the injection-piece (see next Section), allowing for the temperature of the two sides to be different. 
    
    One of the main challenges in the design comes from the fact that, for injection, the trajectory of the 150\,MeV electron bunch to be injected, and produced by the second electron source system (Fig.~\ref{Experiment}), has to be made co-linear with that of the proton bunch by an $\approx$60\,cm-long dipole C-magnet with a maximum vertical aperture between pole pieces of only 10\,cm (see Fig.~\ref{InMagnet}). %
    The available vertical space is very limited, and side access is restricted by the return yoke of the magnet. %
    The injection point must be located at a position along the electron/proton beamline where both the dispersion and its longitudinal derivative are zero.  %
    Both the dispersion and its derivative must remain zero at that point to make possible the alignment of the electron and proton beam trajectories. %
    Therefore, the injection point must be outside of the magnetic field of the dipole magnet, including its fringe fields. %
    
    The SMP source includes screens to align the electron and proton bunch trajectories for seeding~\cite{livio}. %
    The SMP also has screens to block the ionizing laser pulse to vary the length of the plasma~\cite{MuggliVaporSource}. %
    \subsection{Ionization}

    The SMP is ionized by a forward-propagating laser pulse~\cite{josh,gabor1} (Fig.~\ref{Experiment}) that allows for seeding of the SM process with the RIF~\cite{fabian} or with an electron bunch~\cite{livio}. %
    The ionization process is stopped after $\sim$\,10\,m by blocking the laser pulse with a thin ($\sim$200\,\textmu m) aluminum foil placed in the laser beam path. %
    
    The ACP is ionized by a backward-propagating laser pulse that meets the self-modulated proton bunch and the electron bunch at a set location, and defines the entrance of the plasma. %
    This does not produce a density ramp at the entrance of the ACP, though it leads to the proton and electron bunches entering the plasma through a backward moving, sharp, vapor/plasma boundary. %
    The length of the gap between the two plasmas can be varied simply by changing the relative timing between the backward-propagating ionizing laser pulse and the electron and proton bunches. %
    Sending the laser pulse later makes the gap length longer. %
    This laser pulse is also blocked by the (back side of the) thin foil inside the injection-piece. %
    However, for external injection with matching of the electron bunch transverse parameters to the focusing strength of the pure ion column~\cite{veronica} the location of the electron beam waist has to be adjusted accordingly, i.e., maintaining the waist size $\sigma_{r0,e}=\sigma_{r,matched}$ and $d\sigma_{r,e}/dz=0$ at the ACP entrance. %
    Varying the location of the plasma entrance for a fixed electron bunch waist position may allow for determining the matching of the bunch to the plasma focusing~\cite{raffaele}. %
    It may also allow for measuring the effect of the gap length on acceleration and on the parameters of the accelerated bunch. %

\section{Detailed design and implementation}
    \subsection{Mechanical general assembly}

\begin{figure}
    	\centering
    	\includegraphics[width=1.0\columnwidth]{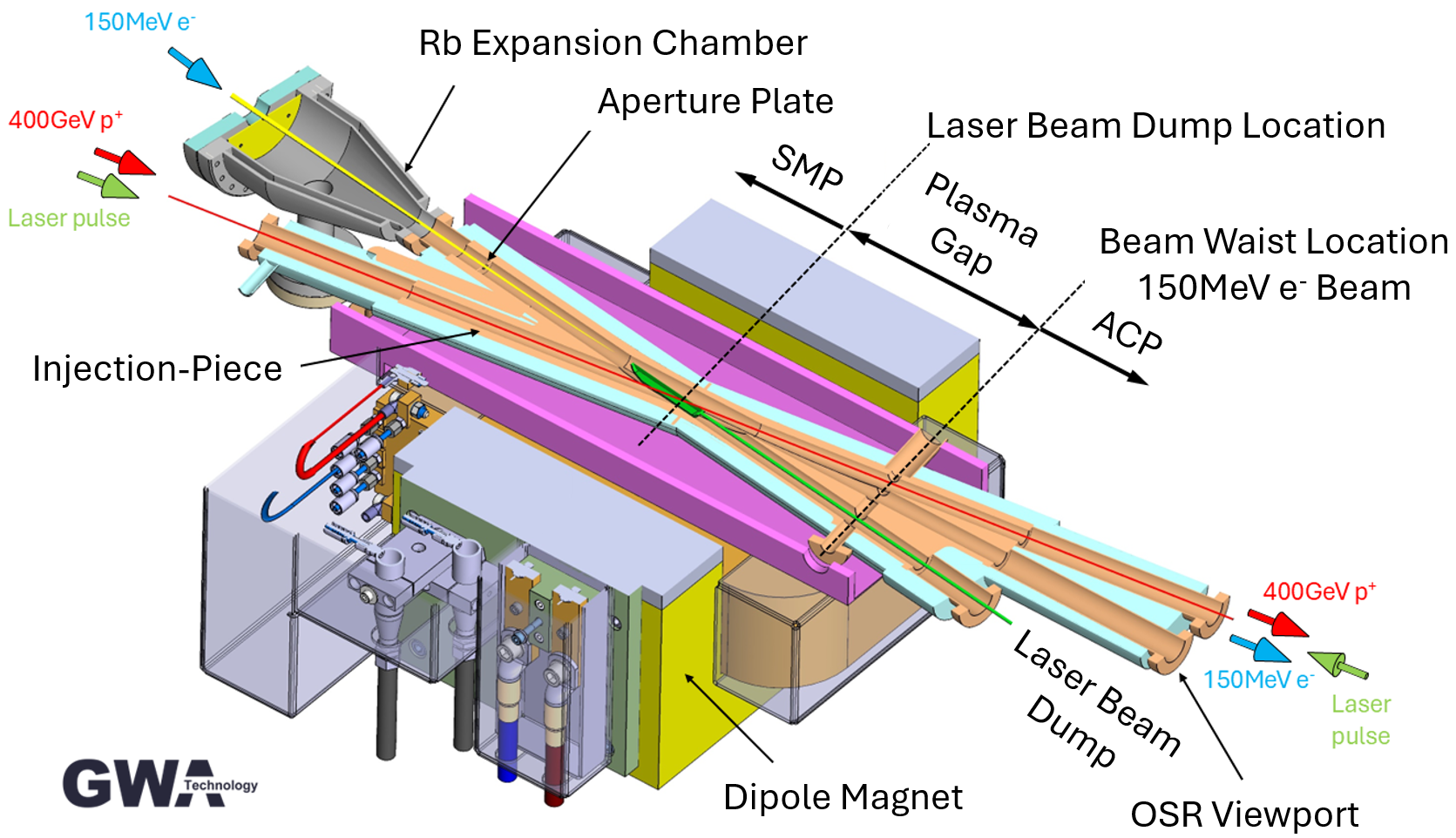}
    	\caption{Mechanical design of the injection-piece viewed on a horizontal section. %
        The plasma gap between electron beam waist location and laser beam dump paddle (green) is shown. %
        Some diagnostics removed for clarity. %
        }
    	\label{MechDesign}
    \end{figure}

    The injection-piece (Fig.~\ref{MechDesign}) that joins the SMP and ACP, and allows the electron beam to enter the source with an incoming angle of 15$^\circ$. %
    The vapor source of the previous experiments were built around a DN40 vacuum system (38.4\,mm inner diameter) that contains the Rb vapor. %
    The injection-piece is therefore based on a similar design. %
    It will be fabricated from 316LN stainless steel for extra low permeability in order to minimize the impact on the dipole magnetic field.
    Upstream of the injection-piece on the electron beam line are an expansion chamber and Rb source reservoir that are based on the existing design. %
    
     \subsection{Dipole magnet integration}
    The dipole magnet that bends the 150 \,MeV electron beam trajectory (relativistic factor $\gamma_e\cong297$, $B\cong0.2$\,T, $L=60$\,cm) 
    by 15$^\circ$ also bends the 400 \,GeV ($\gamma_p\cong427$) proton beam trajectory by $\left(\frac{\gamma_em_e}{\gamma_pm_p}\right)15^\circ\cong0.0056^\circ$ or $\cong0.1\textrm{\,mrad}$ in the opposite direction, where $m_p$ is the proton mass. %
    This is a small, but non-negligible angle since after the experiment the proton bunch travels hundreds of meters and must reach the existing beam dump. %
    The proton beam therefore enters the injection-piece with this pre-compensated angle (see inset Fig.~\ref{VaporSourceGlobal}), and exits towards the dump. %

    \subsection{Laser beam dump}
    The laser beam dump uses an $\approx 200$\,\textmu m thick foil that blocks the ionizing laser pulses and is inserted via a port directly opposite the incoming electron beam (Fig.~\ref{MechDesign}). %
    This allows the foil to be inserted tangentially and close to the electron bunch trajectory, and minimize the distance that the self-modulated proton bunch must travel through only Rb vapor. %
    The foil position is incrementally controlled such that it can be moved (typically 2-3\,mm) after a set number of laser shots in order to prevent ablation breakthrough. %
    In addition, the foil can be fully retracted from the beamline to allow a clear line of sight needed for alignment and commissioning. %
    With this design, a foil measuring 10\,mm$\times$150\,mm is expected to dump up to 40,000 laser shots before a replacement is required. %
    This matches the expected number of laser shots used during a typical experimental campaign, and thus the foil can be replaced without causing any experimental downtime. %
    

    \subsection{Electron beam expansion chamber}
\begin{figure*}
    	\centering
    	\includegraphics[width=1\linewidth]{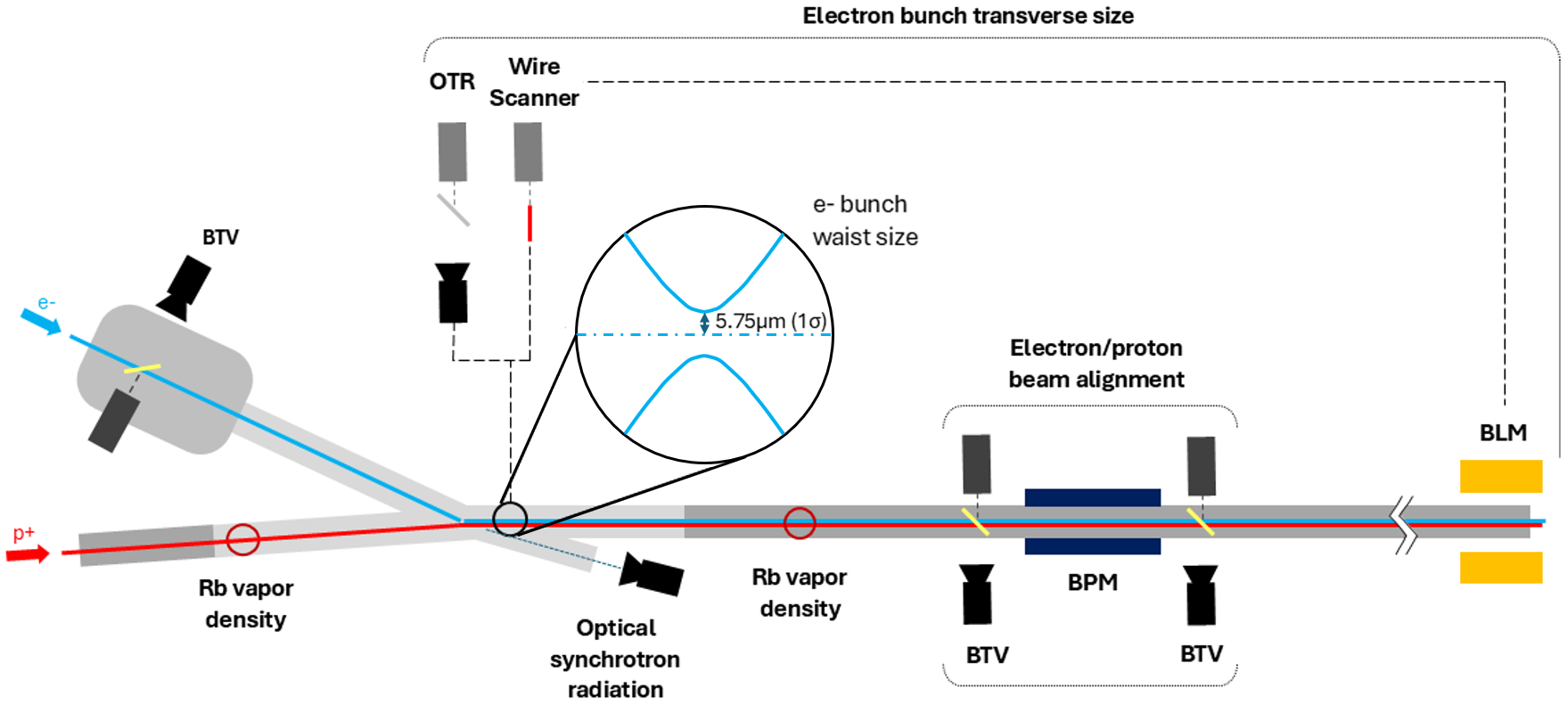}
    	\caption{Schematic of the diagnostics setup (not to scale) in and around the injection-piece. %
        Electron beam waist representation shown in call out and OTR and wire scanner for waist measurement co-located at this point. %
        Laser beam dump port, actuator and foil not shown for clarity.}
    	\label{diagnostics1a}
    \end{figure*}

    The expansion chambers (blue on Fig.~\ref{VaporSourceGlobal}) ensure Rb vapor condenses and freezes on their cooled walls ($\approx15^\circ\textrm{C}$, Rb freezing temperature: 39.3$^\circ$C). %
    The third expansion chamber, located in the electron beamline is much smaller than the two others (beamline chambers 45\,cm diameter; electron beam chamber 16\,cm diameter) because the vapor density gradient has no effect on the experiment since there is no plasma in this region. %
    It is equipped with a vacuum pumping port, argon safety flood port  and recycling reservoir following the design approach used on the two beamline expansion chambers. %
    It includes a movable screen (labeled BTV on Fig.~\ref{diagnostics1a}) to measure the electron beam transverse shape, size and position. %
    It also includes an insertable protection plate to prevent Rb vapor flow up the electron beamline for experiments performed without electron beam. %
    

    \subsection{Heating and thermal performance}

    The first 4\,m of the SMP are heated with a series of 50\,cm-long electrical heaters on copper shells for thermal integration in order to be able to impose a temperature/density step between any two heaters~\cite{MuggliVaporSource}. %
    Uniform heating over the last 6\,m of the SMP and over the ACP is obtained by flowing a thermal fluid (Galden HT270) around the tube containing the Rb vapor, as with previous sources. %
    Fluid temperatures range from $\approx160^\circ\textrm{C}$ to $\approx230^\circ\textrm{C}$ to reach the required vapor/plasma densities. %
    Reservoirs and flow paths are heated with electrical heaters, and maintained within $15^\circ\textrm{C}$ below the vapor tube temperature. %
    This ensures that in the hot zone of the source condensation can only occur in the reservoirs. %
    
    To be able to have different SMP and ACP temperatures/densities, two fluid-circulating systems (Fig.~\ref{TwoFlows} (top)) are used. %
    We note that the relative temperatures difference are expected to be only a few percent. %
    The bottom figure shows the result of detailed flow and thermal analysis, highlighting the fact that $\pm0.5^\circ\mathrm{C}$ temperature uniformity is possible within the injection-piece (middle Fig.). %
    This satisfies the density  uniformity requirements ($\pm0.1\%<0.25\%$ at 500\,K) with a single temperature. %
    The region between the SMP and ACP fluid flows includes an insulating gap between the two fluid chambers (Fig.~\ref{TwoFlows} top) to minimize heat flow when different temperatures are imposed. %

    Heated tubular sections of the beamline are insulated using cylindrical insulation made from calcium silicate and supplemented with fiberglass insulation to minimize heat loss and maximize thermal stability. %
    This approach was successfully used in previous designs, however, is not possible to use for the injection-piece as the spacing inside the dipole magnet is too restrictive. %
    The alternative approach squashes the round vacuum tube to oblong to reduce tube height but maintain tubular cross section. %
    Aerogel insulation was selected because of its very low thermal conductivity, allowing the insulation thickness to be reduced to 15\,mm. %
    This insulation is not self-supporting and requires a custom bounding enclosure to be constructed using PEEK\footnote{Polyether ether ketone, a high-temperature-resistant thermoplastic}. %
    With this approach it is possible to maintain excellent temperature uniformity with an injection-piece with a maximum thickness/height of 95\,mm. %
    This is sufficient to fit between the dipole magnet pole pieces (100\,mm) with some allowance for mechanical tolerances, thermal expansion and metrology alignment constraints.

    In addition, the source(s) and injection-piece must accommodate various diagnostics that can perturb the uniformity of the temperature and thus the densities. %
    Thermal flow simulations of the sub-systems using simplified but representative geometry have been performed using SolidWorks Flow Simulation Computational Fluid Dynamics tool. 
    These simulations show that a combination of fluid heating, electrical heating and insulation can provide the required temperature/density uniformity.

\section{Diagnostics}

The new source includes a number of previously proven diagnostics alongside several new diagnostics required specifically for the injection experiments (Fig.~\ref{diagnostics1a}). %
    
        \subsection{Rb vapor density measurements}
    
        The vapor density is measured using the hook interferometry method at wavelengths around the D1 and D2 lines of the ground state of the Rb atom~\cite{fabianinterf}. %
        This diagnostic was routinely used in previous experiments and will be similarly implemented, and is not described further here. %
        In order to be able to adjust the vapor densities in the ACP and in the SMP with a density step, a minimum of five such diagnostics is required: one at each end of the ACP to guarantee a constant density, and three in the SMP, one in the step section (0 to 4\,m) and two in the long section (4 to 10\,m). %
        Constant densities are obtained by setting constant temperatures in the different sections, and by using the Rb reservoir temperatures to reach a situation where the entire flow of Rb is between each reservoir and its expansion chamber (and not along the source itself). %
        The Rb evaporation surface area in each reservoir and the cross-sectional area of the orifice into each expansion chamber are the same to facilitate reaching this no-flow condition~\cite{plyushchev2017rubidium}. %
        We note again that this region is designed to remain unionized during beam passage and that therefore, neither the vapor density nor its uniformity is critical. %

        \subsection{Optical synchrotron radiation}
        
        The injection-piece (Fig.~\ref{diagnostics1a}) accommodates a port for an optical synchrotron radiation (OSR) measurement of the electron beam size and position at a location along its bent trajectory towards injection~\cite{debdeep}. %
        This measurement is non-intercepting and can thus be performed even on injection events (i.e., with the proton bunch present). %
        The observation port (Fig.~\ref{MechDesign}) uses a sapphire viewport placed at the half angle of the incoming electron beam (i.e. 7.5$^\circ$) and buried into the injection-piece fluid heated section to maintain thermal uniformity. %
        An electrical heater is included at the port exit to prevent thermal losses from introducing a temperature dip in the Rb vapor. %
    
        \subsection{Electron bunch waist size measurement}
        
        To be matched to the focusing for the plasma ion column~\cite{veronica}, the waist size of the bunch at the plasma entrance is given by: $\sigma_{r,matched}=\left(\frac{2\varepsilon_0m_e c^2}{e^2}\right)^{1/4}\left(\frac{\varepsilon_N^2}{\gamma_en_{e0}}\right)^{1/4}$, where $\varepsilon_N$ is the normalized transverse bunch emittance. %
        For $n_{e0}=7\times10^{14}\,\textrm{cm}^{-3}$ and $\varepsilon_N$=2\,mm-mrad, $\sigma_{r,matched}=5.75\textrm{\,\textmu m}$. %
        We are exploring two diagnostics to measure this small transverse size - optical transition radiation (OTR) and a wire scanner. %
        The current mechanical design allows both diagnostic options for commissioning, and either or both could be implemented for the experiments. %
            \subsubsection{Optical transition radiation}
            Using optical transition radiation (OTR) requires a microscope objective lens with a long working distance (LWD) to allow it to be positioned outside the hot zone and be protected from the heat. %
            A suitable lens\footnote{Mitutoyo 375-039} with a LWD of 51\,mm is available that provides enough clearance from the heated beamline for use without active lens cooling. %
            The lens has a $\times$10 magnification and a resolving power of 1.3~\,\textmu m that would enable an image of the electron beam waist size to be resolved~\cite{smallOTR}. %
            The OTR screen is at 45$^\circ$ to the beamline, and moved into and out of the beamline on the horizontal plane with a two-position actuator (Fig.~\ref{diagnostics1a}). %
            The optical setup has a reduced depth of field (6~\,\textmu m), a compromise due to the LWD and high magnification, meaning the vertical beam size can be measured accurately but there will be some uncertainty in the horizontal measurement. %
            The lens, optics and camera are mounted on an x-y stage that allows sub-micron positioning for image focusing and horizontal scanning for improved beam imaging. %
            The expected image based on the OTR point spread function and the anticipated resolution and accuracy need to be studied with numerical simulation to verify the diagnostic design. %

            Both the optical system and the actuator are mechanically integrated to best utilize the physical space available while avoiding clashes with the nearby dipole magnet. %
            \subsubsection{Wire scanner}
            The wire scanner (WS) is a multi-event diagnostic that allows measurement of the electron beam waist. %
            The WS utilizes a 4\,\textmu m tungsten wire rigidly mounted on a support frame that can be moved at a speed of (0.1-0.3)\,mm/s through the beamline. %
            Experiments at Paul Scherrer Institute (PSI)~\cite{wirescannerPSI} show that this geometry is capable of achieving $\approx1$\,\textmu m resolution with similar bunches. %
            The WS faces challenges beyond the PSI setup with limited physical space at the beam waist position, the presence of Rb vapor, temperatures up to 230$^\circ$C and system vibration from fluid pumps. %
            The signal pick-up uses a beam loss monitor (BLM in Fig.~\ref{diagnostics1a}) located approximately 6\,m downstream of the wire scanner. %
            This BLM can be mounted outside the hot zone and be fixed with respect to the WS to allow measurements to be made independently of the thermal expansion of the ACP. %
            
            In addition, the WS may require beam position monitors (BPMs) to correct individual measurements for the electron beam pointing jitter. %
            BPMs used at PSI would be directly suitable for integration into the electron/proton beamline as conditions are equivalent~\cite{PSIcavityBPM}. %
            However, adjustments are required to allow heating by a thermal fluid flow over the external surface, to make the internal materials compatible with Rb, and to prevent damage to measurement electronics during proton bunch transit. %
            This diagnostic is still under development. %
        \subsection{Electron/proton beams alignment}
        
        The electron beam trajectory must be aligned (position and angle) at the entrance of the ACP. %
        These two beams have vastly different sizes and $\beta$-functions at that location: $\sigma_{r0,e}=5.75\textrm{\,\textmu m}$ and $\beta_{0,e}\cong5\textrm{\,mm}$ for the electron, and $\sigma_r=540\textrm{\,\textmu m}$ and $\beta_{0,p}\cong5\textrm{\,m}$ for the proton beam, where $\beta_{0,e,p}$ are the betatron functions at the beam waist. %
        The two beams will therefore be aligned to each other (no plasma) on two screens located approximately 50\,cm from the injection point, where they have comparable sizes. %
        Such screens have already been used in previous experiments for such alignment~\cite{MuggliVaporSource}. %
        These screens naturally integrate with the cavity BPM to form a fluid heated module that neatly fits downstream of the injection-piece (Fig.~\ref{diagnostics1a}). %
           
\section{Summary}
Next AWAKE experiments aimed at demonstrating on-axis external injection and acceleration of an electron bunch with quality in an accelerator driven by a self-modulated proton bunch require two plasmas, a self-modulator and an accelerator, separated by an as-short-as-possible gap. %
We presented the design of a Rb vapor system that fulfills most of the requirements for these experiments. %
It reuses the two Rb vapor sources of previous experiments, and includes an in-between injection-piece that allows for a short gap in plasma density ($\sim30\mathrm{\,cm}$), and for injection of the electron bunch. %
The vapor density is continuous along the entire source, and the gap in plasma density in the injection-piece is obtained by forward (SMP) and backward (ACP) ionization of the vapor by laser pulses. %
The design is based on the same principles and methods successfully used for the two previous vapor sources. %
We therefore expect the new source to meet the requirements for the next experiments. %
The main challenges the design meets are the fitting of the injection-piece between the 10\,cm vertical gap between the pole pieces of the magnet that bends the electron beam trajectory onto that of the proton bunch, and the inclusion of the diagnostics for the electron beam parameters at the injection point. %
Implementation of diagnostics to measure the very small electron beam waist size at the entrance of the accelerator plasma ($\cong6$\,\textmu m) remains a challenge. %
\section{Acknowledgments}
We thank the members of the AWAKE Collaboration and of the technical groups at CERN for their valuable contributions to this work. %
We also thank people at PSI (including B.~Keil, F.~Marcellini, F.~M.~Addesa, G.~L.~Orlandi) for discussions about wire scanners and BPMs, and their possible integration in the AWAKE setup. %

We would finally also like to recognize the engineering design contribution that our fellow author Jim Uncles has made to this paper and the AWAKE experiment over the last 12 years. %
His design talent, commitment, and good humor will be sadly missed by us all (Jim Uncles 1971-2026). %
\bibliographystyle{cas-model2-names}


\end{document}